\RequirePackage[resetlabels]{multibib}
\documentclass[
    journal=nalefd,
    manuscript=letter,
    layout=twocolumn
]{achemso}

\newcites{SI}{Supplementary References}
\let\SavedBibliography\thebibliography
\let\SavedEndBibliography\endthebibliography
\AddToHook{begindocument/end}{%
  \let\thebibliography\SavedBibliography
  \let\endthebibliography\SavedEndBibliography
}

\usepackage[T1]{fontenc}
\usepackage{graphicx}
\usepackage{amsmath}
\usepackage{xcolor}
\usepackage{xspace}
\usepackage{placeins}

\setkeys{acs}{articletitle=true,doi=true}

\newcommand*{\BTO}{BaTiO$_3$\xspace}

\makeatletter
\renewcommand*{\acs@author@fnsymbol}[1]{%
  \ifnum#1=\z@ *%
  \else\ifnum#1>\numexpr\acs@affil@cnt+\acs@footnote@cnt\relax
    \ensuremath{\ifcase\numexpr#1-\acs@affil@cnt-\acs@footnote@cnt\relax
      \or\dagger\or\ddagger\or\S\or\P\or\|\fi}%
  \else\number\numexpr#1-\acs@footnote@cnt\relax
  \fi\fi
}
\makeatother

\author{Chaoshen Zhang}
\affiliation{John A. Paulson School of Engineering and Applied Sciences, Harvard University, Cambridge, MA, USA}
\altaffiliation{These authors contributed equally to this work.}

\author{Temazulu S. Zulu}
\altaffiliation{These authors contributed equally to this work.}
\affiliation{Department of Physics, Harvard University, Cambridge, MA, USA}

\author{Aaron M. Day}
\altaffiliation{These authors contributed equally to this work.}
\affiliation{John A. Paulson School of Engineering and Applied Sciences, Harvard University, Cambridge, MA, USA}
\alsoaffiliation{Department of Physics, Harvard University, Cambridge, MA, USA}

\author{Daniel H. Weir}
\affiliation{Department of Physics, Harvard University, Cambridge, MA, USA}

\author{Zhongshu Liu}
\affiliation{John A. Paulson School of Engineering and Applied Sciences, Harvard University, Cambridge, MA, USA}

\author{Larissa B. Little}
\affiliation{John A. Paulson School of Engineering and Applied Sciences, Harvard University, Cambridge, MA, USA}
\alsoaffiliation{Department of Physics, Harvard University, Cambridge, MA, USA}

\author{Tomas A. Kraay}
\affiliation{John A. Paulson School of Engineering and Applied Sciences, Harvard University, Cambridge, MA, USA}

\author{Jeremy M. Shen}
\affiliation{John A. Paulson School of Engineering and Applied Sciences, Harvard University, Cambridge, MA, USA}

\author{Yunxiang Song}
\affiliation{John A. Paulson School of Engineering and Applied Sciences, Harvard University, Cambridge, MA, USA}

\author{Helena Jackson}
\affiliation{Department of Physics, Harvard University, Cambridge, MA, USA}

\author{Italian Johnson}
\affiliation{John A. Paulson School of Engineering and Applied Sciences, Harvard University, Cambridge, MA, USA}
\affiliation{Department of Physics, Harvard University, Cambridge, MA, USA}

\author{Benazir Fazlioglu-Yalcin}
\affiliation{Department of Physics, Harvard University, Cambridge, MA, USA}

\author{Shin Muramoto}
\affiliation{NIST Center for Neutron Research, National Institute of Standards and Technology, Gaithersburg, MD, USA}

\author{Alexander J. Grutter}
\affiliation{NIST Center for Neutron Research, National Institute of Standards and Technology, Gaithersburg, MD, USA}

\author{Austin Akey}
\affiliation{Center for Nanoscale Systems, Harvard University, Cambridge, MA, USA}

\author{Stephan Kraemer}
\affiliation{Center for Nanoscale Systems, Harvard University, Cambridge, MA, USA}

\author{Neil Sinclair}
\affiliation{John A. Paulson School of Engineering and Applied Sciences, Harvard University, Cambridge, MA, USA}

\author{Charles M. Brooks}
\affiliation{Department of Physics, Harvard University, Cambridge, MA, USA}

\author{Jules A. Gardener}
\affiliation{Center for Nanoscale Systems, Harvard University, Cambridge, MA, USA}

\author{Marko Lon\v{c}ar}
\affiliation{John A. Paulson School of Engineering and Applied Sciences, Harvard University, Cambridge, MA, USA}

\author{Julia A. Mundy}
\email{mundy@fas.harvard.edu}
\affiliation{John A. Paulson School of Engineering and Applied Sciences, Harvard University, Cambridge, MA, USA}
\alsoaffiliation{Department of Physics, Harvard University, Cambridge, MA, USA}

\title{Monolithic Photonic Integration of
BaTiO$_3$-on-Insulator by Hybrid Molecular-Beam Epitaxy}

\keywords{barium titanate, hybrid molecular-beam epitaxy,
nanofabrication, integrated photonics}

\begin{document}


\begin{abstract}
Chip scale electro-optic (EO) devices underpin a wide range of classical and quantum communication technologies. Thin-film barium titanate (\BTO) promises to extend the reach of
integrated electro-optics with a large electro-optic coefficient (>\ensuremath{1300\,\mathrm{pm}\,\mathrm{V}^{-1}}). Hybrid metal-organic molecular-beam epitaxy (hMBE)
enables stoichiometric synthesis of \BTO at accelerated rates
(>\ensuremath{100\,\mathrm{nm}\,\mathrm{h}^{-1}})
gated by an adsorption-controlled deposition from a titanium metal-organic
precursor. Here, we demonstrate monolithic photonic integration
of 200 nm thin-film \BTO-on-insulator synthesized by hMBE.
We find a propagation loss of
$<\ensuremath{0.35\,\mathrm{dB}\,\mathrm{cm}^{-1}}$
in etched waveguides and a single-arm $V_\pi L$ of
\ensuremath{1.44\,\mathrm{V}\!\mathrm{cm}} in Mach-Zehnder modulators (MZM) , corresponding to an effective
electro-optic coefficient of $r_\mathrm{eff} = \ensuremath{132\,\mathrm{pm}\,\mathrm{V}^{-1}}$. We perform atomic-scale characterization of \BTO post fabrication to analyze the material quality and identify barium depleted regions at the bottom of our device waveguides. 
These results identify a path to post device materials characterization for monolithic \BTO and could provide a pathway to improving the integration strategy for future \BTO photonic devices.
\end{abstract}


\section{Introduction}

Integrated electro-optic (EO) modulators provide a compact,
energy-efficient, and high-speed interface between electrical
and optical signals for communications, sensing, and computing.
Thin-film lithium niobate (TFLN) has become the leading
platform~\cite{Wang2018CMOS,Hu2025Electrooptics}, with
Mach--Zehnder modulators (MZMs) reaching half-wave
voltage--length products ($V_\pi L$) of
\ensuremath{2.2\,\mathrm{V}\!\mathrm{cm}}
at the telecommunication C-band when operating in a push-pull configuration.
Barium titanate (\BTO) has an electro-optic coefficient that is more than 40 times that of lithium niobate ($\mathrm{r_{42}}$>$1300\,\mathrm{pm}\,\mathrm{V}^{-1}$)[Fig.~\ref{fig:growth}(a)]
~\cite{johnston1965determination,Zgonik1994Tensors} and promises to push performance beyond the current limit and enable
substantially more compact devices.

Despite the promising developments in recent device integration, there is a hierarchy in the EO responses reported for \BTO.  Intriguingly, the largest values are obtained on thin films via free space measurement~\cite{suceava2026colossal, ross2026quantum}, where the measured EO can exceed that of bulk \BTO by an order of magnitude.  
Integrated devices, however, have yet to record these values, with a measured EO response that falls short of bulk \BTO.
Thin films probed by strip-loaded waveguides, where the guided mode overlaps the unetched \BTO slab to retain a large fraction of its response, reported effective electro-optic coefficients ($\mathrm{r_{eff}}$) of up to $950\,\mathrm{pm}\,\mathrm{V}^{-1}$~\cite{meng2026heterogeneous}. Waveguides etched directly into the \BTO provide the highest mode-field overlap and thus the most optimal structure for device integration.
To date, these devices consistently show low EO values, typically between $90 - 200\,\mathrm{pm}\,\mathrm{V}^{-1}$~\cite{Posadas2021Sputtering, Dong2023Monolithic, Kim2026Lowloss},
an order of magnitude below those of the bulk \BTO crystal. These variations in EO response can be due to multiple factors, stemming from both the material and device fabrication quality. It is therefore imperative to probe the structural quality of \BTO pre- and post-device fabrication to provide insights into improving device performance. 

Single-crystalline thin-film \BTO has been synthesized by radio-frequency
(RF) sputtering~\cite{Posadas2021Sputtering,Dong2023Monolithic},
pulsed laser deposition
(PLD)~\cite{petraru2002ferroelectric,meng2026heterogeneous}
and molecular-beam epitaxy
(MBE)~\cite{abel2013mbe,abel2019large}.
Among these methods, MBE allows precise atomic layer by-layer
 deposition that results in single-crystalline
thin films with fewer defects that degrade device
performance~\cite{Mazet2015Review}.
However, MBE deposition of \BTO is slow 
($<$\ensuremath{20\,\mathrm{nm}\,\mathrm{h}^{-1}}) due to the low elemental titanium flux 
and requires continual tuning of barium and titanium flux to maintain
stoichiometric films. This presents
challenges for the scalable manufacturing of sufficiently thick films ($>$200 nm) required for optical devices~\cite{Lapano2019Scaling}.
Hybrid metal-organic MBE (hMBE) addresses both limitations by supplying
titanium oxide from a metal-organic precursor
(titanium tetraisopropoxide, TTIP), whose self-limiting
incorporation provides a wide stoichiometric
adsorption-controlled growth window
~\cite{Jalan2009Hybrid,FazliogluYalcin2023Stoichiometric},
reaching growth rates above
\ensuremath{100\,\mathrm{nm}\,\mathrm{h}^{-1}},
far higher than conventional MBE
~\cite{Tian2026Wafer,zulu2026heterogeneous}.
Although hMBE synthesis of \BTO has been studied extensively
over the past decade
~\cite{Nunn2021Hybrid,FazliogluYalcin2023Stoichiometric,
Manjeshwar2025Switching,Choo2025Membranes,
Tian2026Wafer,zulu2026heterogeneous},
monolithically integrated photonic devices using hMBE-synthesized
\BTO have not yet been demonstrated.

Here, we demonstrate monolithically integrated photonic devices using hMBE synthesized \BTO thin films [Fig.~\ref{fig:growth}(b)]. We synthesized \BTO on SrTiO$_3$/SiO$_2$/Si substrates,
making the fabrication process transfer-free. 
The microring resonators reach an intrinsic quality factor
($Q_\mathrm{i}$) of \ensuremath{1.31\times10^{6}}, comparable to the
best reported values for monolithic \BTO~\cite{Kim2026Lowloss,Berman2026Monolithic},
and the Mach--Zehnder modulators (MZMs) exhibit a single-arm-driven
$V_\pi L$ of \ensuremath{1.44\,\mathrm{V}\!\mathrm{cm}}, corresponding
to an effective electro-optic coefficient of
$r_\mathrm{eff} = \ensuremath{132\,\mathrm{pm}\,\mathrm{V}^{-1}}$.
Scanning transmission electron microscopy (STEM) post
fabrication shows that the crystal structure is preserved
to within $\sim$\ensuremath{1\,\mathrm{nm}}
of the etched sidewalls. We also observe barium defective regions that form near the corners of the etched sidewalls, suggesting that nanoscale defects in the etched structures could be degrading device performance.

\section{Results and Discussion}

\begin{figure}
    \includegraphics[
        width=\columnwidth,
        height=0.58\textheight,
        keepaspectratio
    ]{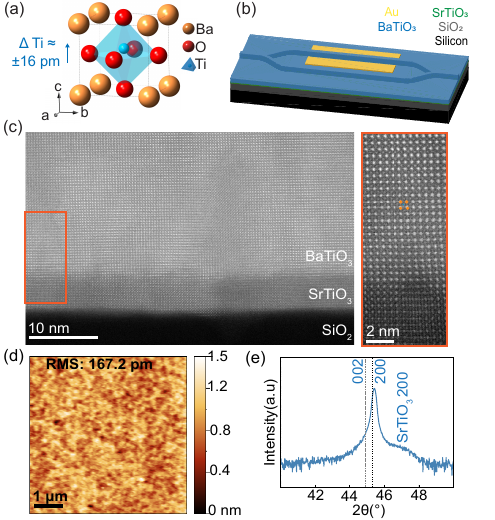}
    \caption{Synthesis of \BTO on SrTiO$_3$/SiO$_2$/Si.
    (a) The tetragonal crystal structure of \BTO~where the titanium is slightly displaced from the center (non-centrosymmetric) giving rise to its electro-optical properties.
    (b) Schematic of an MZM device on hMBE synthesized stack of \BTO on SrTiO$_3$/SiO$_2$/Si.
    (c) HAADF-STEM of as synthesized \BTO.
    (d) AFM indicates a smooth surface of the synthesized film
    with an RMS of \ensuremath{167.2\,\mathrm{pm}}. (e) The XRD pattern shows Bragg reflections of single
    crystalline $a$-axis out-of-plane \BTO that is 200 nm thick.
   }
    \label{fig:growth}
\end{figure}


Using hMBE, we synthesized \ensuremath{200\,\mathrm{nm}}-thick \BTO films
on SrTiO$_3$/SiO$_2$/Si substrates with a
\ensuremath{5\,\mathrm{nm}} SrTiO$_3$ layer and a
\ensuremath{3\,\mu\mathrm{m}} SiO$_2$ layer obtained from
La Luce Cristallina (Suppl. Fig. 1). Accessing the electro-optic response on-chip requires confining the optical mode within crystalline thin-film \BTO. Conventionally, SiO$_2$ is used to provide a refractive index contrast between the two materials, enabling light to be mostly confined in the \BTO layer. SiO$_2$ is amorphous, and thus a single crystalline \BTO cannot be directly synthesized on this template. Instead, silicon-on-insulator (SOI) substrates are used, where a thin seed layer of SrTiO$_3$ is synthesized on the silicon to enable the epitaxy of \BTO\cite{hubbard_thermodynamic_1996}. Subsequently, the  silicon layer is oxidized, resulting in the SrTiO$_3$/SiO$_2$/Si stack \cite{ortmann_epitaxial_2019}. 

Prior to synthesis, we cleaned the SrTiO$_3$/
SiO$_2$/Si template using a dynamic rinse with acetone and isopropyl alcohol, followed by ultrapure isopropyl alcohol. We then loaded the substrates into an MBE chamber (Veeco GenXplor)
that has been fitted with a metal-organic delivery system (SVT).
We used a quartz crystal microbalance to calibrate the barium flux ($\sim 3.6 \times 10^{13}$ atoms/cm$^2$$\cdot$ sec) and heated the TTIP precursor to temperatures between \ensuremath{55\,{}^{\circ}\mathrm{C}} - \ensuremath{58\,{}^{\circ}\mathrm{C}}. These temperatures corresponded to a stoichiometric \BTO~thin-film synthesis window with TTIP foreline pressures of 1.220 - 1.265 Torr. The substrate was heated to a thermocouple temperature of \ensuremath{800\,{}^{\circ}\mathrm{C}} in molecular oxygen at \ensuremath{1\times10^{-6}} Torr. 
To monitor the film surface morphology during synthesis,
we used \textit{in-situ} Reflection High Energy Electron
Diffraction (RHEED) (Suppl. Fig. 1, Suppl. Fig. 2 and Suppl. Fig. 3).

Following \BTO synthesis, we characterize the thin films using 
X-ray diffraction (XRD) [Fig.~\ref{fig:growth}(e)] (Suppl. Fig. 2).
Nelson–Riley extrapolation~\cite{Nelson1945Extrapolation}
gives an out-of-plane lattice parameter of
\ensuremath{3.989\,\text{\AA}}, which is close to the expected
$a$-axis lattice parameter of
\ensuremath{3.997\,\text{\AA}}~\cite{Kwei1993Structures}. This is indicative of an out-of-plane compressive strain of about -0.20\% meaning we have in-plane tensile strain imposed on the \BTO thin film. Tensile strain is imposed on the \BTO while cooling to room-temperature following deposition~\cite{Vaithyanathan2006Caxis}.
The films were cooled rapidly
(\ensuremath{50\,{}^{\circ}\mathrm{C}\,\mathrm{min}^{-1}}),
which resulted in a largely $a$-axis-oriented film;
with slower cooling, the films tend toward $c$-axis
orientation (Suppl. Fig. 4).
This trend contrasts with a recent
report~\cite{Reynaud2025Cooling} but agrees with
an earlier study~\cite{Li2022Phasefield}. 
In thicker films (>230 nm) cooled faster than
\ensuremath{1\,{}^{\circ}\mathrm{C}\,\mathrm{min}^{-1}},
we also observed crystallographic cracking along the
in-plane \BTO crystal axes (Suppl. Fig. 5).
We observe these cracks to be specific to this
SrTiO$_3$/SiO$_2$/Si stack, as seen by other work on the same stack~\cite{Posadas2021Sputtering}. 

\textit{Ex-situ} atomic force microscopy
(AFM) shows a smooth film surface with a root-mean-square
(RMS) roughness of \ensuremath{167.2\,\mathrm{pm}}
[Fig.~\ref{fig:growth}(d)] comparable to the starting SrTiO$_3$/SiO$_2$/Si template (Suppl. Fig. 1) and the smoothest BaTiO$_3$ films reported on silicon \cite{Tian2026Wafer}.
We perform atomic-resolution high-angle annular dark-field scanning transmission electron microscopy (HAADF-STEM) imaging of the stack as shown in Fig. 1(c). We observe clear atomic-number contrast between the SiO$_2$ layer and the crystalline SrTiO$_3$ and BaTiO$_3$ layers, with interdiffusion limited to 1-2 unit cells.  We observe highly ordered crystalline \BTO [Fig.~\ref{fig:growth}(c)], with some regions showing enhanced defect densities (Suppl. Fig. 6).  It appears that there are some threading dislocations that originate in the SrTiO$_3$ and propagate to the \BTO thin-film (Suppl. Fig. 6).  We also observe some additional dislocations in the \BTO, likely due to the large lattice mismatch between \BTO and the SrTiO$_3$/SiO$_2$/Si substrate. 

We additionally perform time-of-flight secondary ion mass spectrometry (ToF-SIMS) to probe carbon concentration in the hybrid MBE synthesized \BTO and other possible impurities in the waveguide structures post device fabrication. We do not find any significant carbon impurities incorporated into the thin-film structures from hybrid MBE synthesis, which is consistent with the high growth temperatures that prevent the incorporation of these into the thin-film \cite{jalan2009analysis}. We also do not find other significant impurities post device fabrication (Suppl. Fig. 7).


\begin{figure*}[tp]
    \centering
    \includegraphics[
        width=\textwidth,
        height=0.58\textheight,
        keepaspectratio
    ]{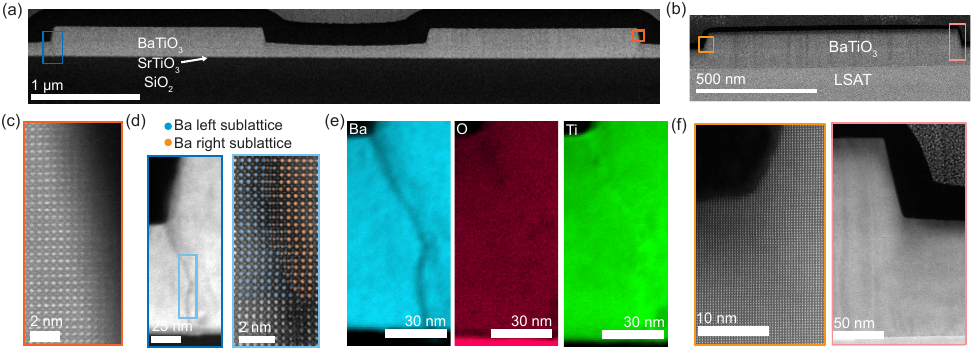}
    \caption{Post device fabrication \BTO characterization.
    (a) Cross-sectional HAADF-STEM image of the \BTO rib
    waveguide on SrTiO$_3$/SiO$_2$/Si. (b) Cross-sectional HAADF-STEM image of \BTO rib
    waveguide on LSAT (100). (c)  Atomic-resolution image of the 
rib waveguide wall of \BTO on SrTiO$_3$/SiO$_2$/Si shows a single crystalline structure to within \ensuremath{1 \mathrm{nm}} of the wall edge after fabrication. (d) The EELS imaging region around a defective region observed at the vertex of the side walls of the rib waveguide.The defective region propagates through an antiphase boundary. Barium atomic columns of the left (blue) and right (orange) sublattice are highlighted as a guide to the eye. (e) Ba-$M_{4,5}$ (blue), Ti-$L_{3,4}$ (red) and O-$K$ (green) EELS map images, demonstrating a depletion of barium from the defective region. (f) Zoomed in images at the corner of \BTO on LSAT showing no defective regions on this stack under the same fabrication conditions.
     }
    \label{fig:devices}
\end{figure*}


We fabricated devices on the \BTO-on-insulator
film over a
\ensuremath{1\,\mathrm{cm}\times1\,\mathrm{cm}}
deposition area.
Waveguides were patterned in ma-N~2405 resist by
\ensuremath{150\,\mathrm{keV}} electron-beam lithography
and developed in AZ-726 for \ensuremath{1\,\mathrm{min}}.
Reactive ion etching then removed
\ensuremath{110\,\mathrm{nm}} of \BTO at
\ensuremath{0.44\,\mathrm{nm}\,\mathrm{s}^{-1}}, using an Ar/Cl$_2$ chemistry with Ar making up
\ensuremath{95\,\%} of the total gas
flow~\cite{Kim2026Lowloss}.
AFM analysis found the etching process to yield a sidewall angle of $72^\circ$ (Suppl. Fig. 8). 
After etching, the sample underwent wet treatments.
A \ensuremath{60\,{}^{\circ}\mathrm{C}} deionized-water
bath dissolved residual BaCl$_2$ formed during etching.
A \ensuremath{45\,{}^{\circ}\mathrm{C}}
\ensuremath{10\,\%} KOH solution then removed the remaining
etch-deposited byproduct.
Finally, an \ensuremath{80\,{}^{\circ}\mathrm{C}} PG
remover bath cleaned the electron-beam resist.
The sample was then annealed in a tube furnace at
\ensuremath{600\,{}^{\circ}\mathrm{C}} for
\ensuremath{4\,\mathrm{h}} in O$_2$, with a
\ensuremath{4\,\mathrm{h}} ramp to/from the set-point.
We find the anneal key to restoring low
optical loss (Suppl. Fig. 9).
For the EO devices, an electrode lift-off mask was then
patterned by 
photolithography (\ensuremath{375\,\mathrm{nm}}), the surface was treated with O$_2$ plasma
to improve the metal--dielectric interface, and
\ensuremath{30\,\mathrm{nm}} of titanium and
\ensuremath{400\,\mathrm{nm}} of aluminum were deposited
by thermal evaporation (Suppl. Fig. 10).

Following waveguide device fabrication, we extract a lamella (Suppl. Fig. 8) from this device for STEM imaging analysis, as shown by the cross section in  Fig.~\ref{fig:devices}(a). Near the etched sidewall [Fig.~\ref{fig:devices}(c)],
we observe that the \BTO remains crystalline, with disorder confined to approximately
\ensuremath{1\,\mathrm{nm}}, or three atomic planes,
from the sidewall. We observe a defective region that propagates from the substrate interface to the vertex of the \BTO waveguide through antiphase boundaries in the Barium sublattice [Fig.~\ref{fig:devices}(d)] (Suppl. Fig. 11). In this picture, the defective regions are more pronounced on the outer corners of the waveguides (Suppl. Fig. 8).
Using electron energy-loss spectroscopy (EELS), we perform elemental analysis on the defective region. The EELS maps from the Ba-$M_{4,5}$, Ti-$L_{3,4}$ and O-$K$ edges are shown in Fig. 2(e). There is a notable depletion of barium from this region, consistent with the reduction in the HAADF-STEM imaging contrast. We observe a lower concentration of oxygen at the top of the barium-deficient region compared to the bottom. We also observe enhanced titanium in this area, indicating that we have a defective region that is not stoichiometric post fabrication. With surface imaging performed post fabrication, such as scanning electron microscopy SEM and AFM, these features are not visible, highlighting the importance that STEM could have in post fabrication analysis. We hypothesize that the strain and dislocations through the film, combined with steep sidewall angles during fabrication, led to defective region. The barium could have then been selectively removed during the post etch processes. We additionally imaged a 200 nm-thick \BTO waveguide on $\mathrm{(LaAlO_3)_{0.3}(Sr_2AlTaO_6)_{0.7}}$ (LSAT) (100) [Fig.~\ref{fig:devices}(b)] that has been fabricated with the same conditions as the film on SrTiO$_3$/SiO$_2$/Si -- LSAT has a closer thermal expansion to the film ($8.2 \times 10^{-6}$ and \BTO is $9.4 \times 10^{-6}$)~\cite{zulu2026heterogeneous}. We notice that in this case, there are no defective regions that form at the bottom of the sidewall [Fig.~\ref{fig:devices}(f)]. This could be because this stack has a closer thermal expansion to the \BTO thin-film, thus leading to less additional strain being imposed on the film during cooling when compared to \BTO on SrTiO$_3$/SiO$_2$/Si. In this case, we also note that the \BTO on LSAT is more mixed $a$-axis and $c$-axis out-of-plane (Suppl. Fig. 12).


\begin{figure}[!htbp]
    \centering
    \includegraphics[
        width=\columnwidth,
        height=0.48\textheight,
        keepaspectratio
    ]{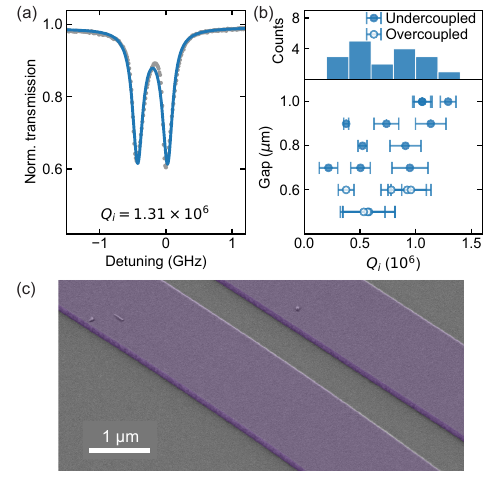}
    \caption{High-Q \BTO microring resonator.
    (a) Normalized transmission of a representative resonance,
    showing a split resonance with a fitted intrinsic quality
    factor $Q_\mathrm{i} =
    \ensuremath{1.31\times10^{6}}$.
    (b) $Q_\mathrm{i}$ versus ring-bus coupling gap for
    18 devices (bottom), with the histogram of
    $Q_\mathrm{i}$ (top). Error bar shows spread over
    resonances.
    (c) False-colored SEM image of the coupling region
    between the bus waveguide and the ring resonator (waveguide is purple).}
    \label{fig:rings}
\end{figure}


Following nanoscale materials characterization, we measured the optical
loss and EO performance of the hMBE \BTO devices.
Light from a C-band tunable laser (Santec TSL-570) was
coupled to the chip through grating couplers with an
\ensuremath{8^{\circ}} fiber array, and we extracted
the quality factors of microring resonators
from transmission spectra.
The rings have a diameter of
\ensuremath{200\,\mu\mathrm{m}} and a fixed waveguide
width of \ensuremath{1.5\,\mu\mathrm{m}},
and the ring--bus coupling gap was swept.
All measured devices show resonance splitting induced
by backscattering [Fig.~\ref{fig:rings}(a)].
The median splitting of \ensuremath{0.86\,\mathrm{GHz}}
indicates strong coherent backscattering between the
clockwise and counterclockwise
modes~\cite{Kippenberg2002Modal}.
For the best devices, we measured $Q_\mathrm{i}$ up to
\ensuremath{1.31\times10^{6}}  [Fig.~\ref{fig:rings}(a)],
comparable to the best values reported for thin-film \BTO
resonators to date~\cite{Kim2026Lowloss,Raju2025HighQ,Berman2026Monolithic}.
Across 18 devices, the median $Q_\mathrm{i}$ is
\ensuremath{0.76\times10^{6}}, and the intrinsic loss
increases with the coupling strength
($\propto 1/\text{gap}$)  [Fig.~\ref{fig:rings}(b)].
Specifically, the fitted median $Q_\mathrm{i}$ differs
by a factor of 2 between devices with
\ensuremath{1\,\mu\mathrm{m}} and
\ensuremath{0.5\,\mu\mathrm{m}} gaps
(\ensuremath{1\times10^{6}} vs
\ensuremath{0.5\times10^{6}}).
We therefore take
$Q_\mathrm{i} > \ensuremath{1\times10^{6}}$
for the largest-gap (\ensuremath{1\,\mu\mathrm{m}})
devices to the propagation loss estimate, corresponding to
a waveguide loss of
$<\ensuremath{0.35\,\mathrm{dB}\,\mathrm{cm}^{-1}}$.


\begin{figure}[!htbp]
    \centering
    \includegraphics[
        width=\columnwidth,
        height=0.48\textheight,
        keepaspectratio
    ]{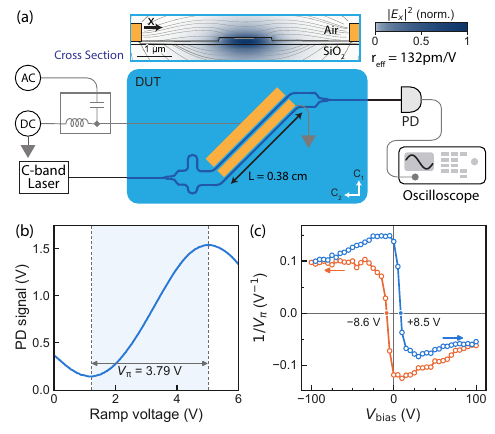}
    \caption{Electro-optic characterization of hMBE
    synthesized \BTO at C-band.
    (a) Measurement setup with the unbalanced MZM.
    Inset: simulated optical mode and applied field lines
    in the waveguide cross-section
    ($r_\mathrm{eff} =
    \ensuremath{132\,\mathrm{pm}\,\mathrm{V}^{-1}}$).
    $\mathrm{c_1}$, $\mathrm{c_2}$ represents the $c$-axis of the two domain variants of the poled BTO film. DUT: device under test; PD: photodetector.
    (b) MZM transmission under a ramp signal,
    $V_\pi L =
    \ensuremath{1.44\,\mathrm{V}\!\mathrm{cm}}$.
    (c) Hysteresis measurement of \BTO EO response
    performed on integrated MZM, showing domain
    switching near \ensuremath{\pm 8.5\,\mathrm{V}}.}
    \label{fig:eo}
\end{figure}


To characterize the electro-optic response, we fabricated unbalanced
MZMs with a length of
$L = \ensuremath{0.38\,\mathrm{cm}}$ and a
\ensuremath{6\,\mu\mathrm{m}} electrode gap
[Fig.~\ref{fig:eo}(a)].
Light was coupled with lensed fibers, and a bias tee combined
a DC bias with the AC modulation signal applied to the
electrodes, while the photodetector signal was recorded
on an oscilloscope.
To maximize the EO response projected onto the quasi-fundamental
TE mode, the waveguides in the MZM section were oriented
at \ensuremath{45^{\circ}} relative to the [100] axis of the SrTiO$_3$
buffer layer~\cite{Chelladurai2025Pockels}.

Synthesis of $a$-axis oriented \BTO on silicon is known to
result in bifurcated $c$-axis domains in plane~\cite{Eltes2019Modulator,Chelladurai2025Pockels}.
This results in four orthogonal ferroelectric domain
variants, two antiparallel per in-plane axis, that are equally populated and thus there is
no net polarization at equilibrium.
Poling is therefore critical to drive the film into
a regime dominated by only the two variants, one per axis,
whose polarization projects positively onto the applied field.
We note that in this poled condition, the theoretical
reduction in effective electro-optic effect is only 7~\%, relative to a single-domain film~\cite{Chelladurai2025Pockels}.
We poled the devices by applying
\ensuremath{150\,\mathrm{V}} across the electrodes
for \ensuremath{1\,\mathrm{h}} with a source meter.

We drove the single-arm MZM with a 200~kHz,
\ensuremath{6\,\mathrm{V}} peak-to-peak ramp and a
\ensuremath{-7\,\mathrm{V}} DC bias, so that the
modulation spans more than a $\pi$ phase shift.
We measured
$V_\pi = \ensuremath{3.79\,\mathrm{V}}$
[Fig.~\ref{fig:eo}(b)], corresponding to
$V_\pi L =
\ensuremath{1.44\,\mathrm{V}\!\mathrm{cm}}$.
From this result, we extract an effective EO coefficient
$r_\mathrm{eff} =
\ensuremath{132\,\mathrm{pm}\,\mathrm{V}^{-1}}$
[Fig.~\ref{fig:eo}(a), inset]. Increasing the film thickness would further improve
this figure of merit by increasing the mode--material overlap.

Finally, we characterized the hysteresis of the EO
response by extracting $V_\pi$ as a function of DC bias.
A \ensuremath{0.4\,\mathrm{V}} peak-to-peak AC signal
was superimposed on a swept DC bias, and at each bias,
the laser wavelength was swept across 1 free spectral range (FSR) of the MZM so that
the transmission crosses the quadrature point,
giving the maximum EO response.
Domain switching occurs at
\ensuremath{\pm 8.5\,\mathrm{V}~(7~\mathrm{kV}\,\mathrm{m^{-1}} \text{ at waveguide})}
[Fig.~\ref{fig:eo}(c)]; ferroelectric hysteresis of
the EO response has likewise been reported in
\BTO-on-Si devices~\cite{Abel2019Pockels}.
The loop is asymmetric: the EO response is stronger
under negative DC bias than under positive DC bias.
We attribute this to the initial poling under negative bias, which leaves a
remnant polarization that the hysteresis sweep do not fully reverse.
Overall, these measurements provide, to our knowledge,
the first characterization of the passive and EO
performance of integrated devices fabricated in
hMBE-grown \BTO-on-insulator.


We have demonstrated integrated photonic devices
fabricated on hMBE-synthesized \BTO.
The \ensuremath{200\,\mathrm{nm}} \BTO film is synthesized
on a SrTiO$_3$/SiO$_2$/Si substrate, enabling a
transfer-free process from synthesis to device measurement.
STEM imaging shows that our films are mostly robust to device
fabrication, with disorder confined to 3 atomic layers
from the etched sidewall.
Microring resonators reach $Q_\mathrm{i}$ up to
\ensuremath{1.31\times10^{6}}
(median \ensuremath{0.76\times10^{6}} over 18 devices),
comparable to the state of the art for thin-film \BTO
~\cite{Kim2026Lowloss,Raju2025HighQ,Berman2026Monolithic}.
Active characterization of our \BTO MZMs
(\ensuremath{0.38\,\mathrm{cm}}-long) reveals
$V_\pi = \ensuremath{3.79\,\mathrm{V}}$,
$V_\pi L =
\ensuremath{1.44\,\mathrm{V}\!\mathrm{cm}}$,
and $r_\mathrm{eff} =
\ensuremath{132\,\mathrm{pm}\,\mathrm{V}^{-1}}$,
with ferroelectric switching at
\ensuremath{\pm 8.5\,\mathrm{V}}.
Combined with the wide stoichiometric growth window
and high growth rate of hMBE, these results establish
hMBE synthesized \BTO as a candidate platform for
scalable, monolithic \BTO photonics.

The EO coefficient, nevertheless, remains well below
that of bulk
\BTO~\cite{Zgonik1994Tensors,meng2026heterogeneous}. During synthesis, the \BTO thin films accommodate a lattice mismatch with silicon by developing defects that propagate from the SrTiO$_3$ layer. Post synthesis, our films have imposed tensile strain (Suppl. Fig. 13)  upon cooling due to the relatively large thermal expansion mismatches on the \BTO/SrTiO$_3$/SiO$_2$/Si stack that can modify the relative Ti-O displacements in the \BTO lattice and polarization, thus contributing to a low EO response. Post fabrication, the introduction of barium depleted regions mean some parts of the lattice are non-stoichiometric and this could additionally contribute to reduced EO responses in the \BTO thin films. This highlights the strong dependence of the EO
response of \BTO films on their
microstructure~\cite{Kormondy2017Microstructure}.

Future work intends to extend the performance of
monolithic hMBE-grown \BTO photonics through optmization of the microstructural properties that affect \BTO, including exploring substrate stacks with a close thermal expansion to \BTO and compatible with wafer-scale device fabrication.
By combining rapid stoichiometric growth with advanced
nanofabrication processes, this work establishes
hMBE \BTO as a promising platform for developing
high-performance EO photonics.

\FloatBarrier


\begin{suppinfo}
Additional materials characterization: RHEED, XRD, SIMS and optical microscopy.
\end{suppinfo}


\begin{acknowledgement}
We thank Jiayu Yang, Keith Powell, Donald Witt, and Kyeong-Yoon Baek for helpful discussions. This work was supported by the NSF Engineering Research Center for Quantum Networks (CQN) under award no.~606947 and by DARPA HARQ under award no.~HR0011-26-9-E120. Device fabrication was performed in part at the Harvard University Center for Nanoscale Systems (CNS), a member of the National Nanotechnology Coordinated Infrastructure Network (NNCI), which is supported by the National Science Foundation under award no.~ECCS-2025158. C.Z.\ acknowledges support from the Harvard-AWS Center for Quantum Networking. T.S.Z.\ acknowledges support from the Schlumberger Faculty for the Future Fellowship. A.M.D.\ acknowledges support from the Harvard Quantum Initiative Prize Postdoctoral Fellowship and the Harvard Aramont Fellowship for Emerging Science Research. T.A.K. and J.M.S. acknowledge support from the National Science Foundation Graduate Research Fellowship Program under Grant Nos. DGE 2140743 (T.A.K.) and DGE 2630152 (T.A.K., J.M.S.) for this work. Any opinions, findings, and conclusions or recommendations expressed in this material are those of the authors and do not necessarily reflect the views of the National Science Foundation. Unless otherwise noted, the NIST work was funded solely by the U.S.\ government. Certain commercial equipment, instruments, or materials are identified in this paper in order to specify the experimental procedure adequately; such identification does not imply recommendation or endorsement by NIST, nor does it imply that the items identified are necessarily the best available for the purpose.

\end{acknowledgement}


\noindent\textbf{Competing Interests.}
L.B.L. is currently involved in developing barium titanate
technologies at Epitactic Inc.


\par\medskip
\noindent\textbf{Data Availability.}
All data supporting conclusions drawn are present in
the Main Text and/or Supporting Information.
Raw measurement data may be obtained from the authors
upon reasonable request.


\clearpage
\bibliography{references}
\clearpage

\IfFileExists{Figures/TOC.pdf}{%
    \begin{tocentry}
        \centering
        \includegraphics[
            width=3.25in,
            height=1.75in,
            keepaspectratio
        ]{Figures/TOC.pdf}
    \end{tocentry}
}{}

\clearpage

\onecolumn

\renewcommand{\thefigure}{S\arabic{figure}}
\setcounter{figure}{0}

\begin{center}
    \textbf{\large Supporting Information}
\end{center}

\begin{figure}[h!]
    \centering
    \includegraphics[
        width=\textwidth,
        height=0.58\textheight,
        keepaspectratio
    ]{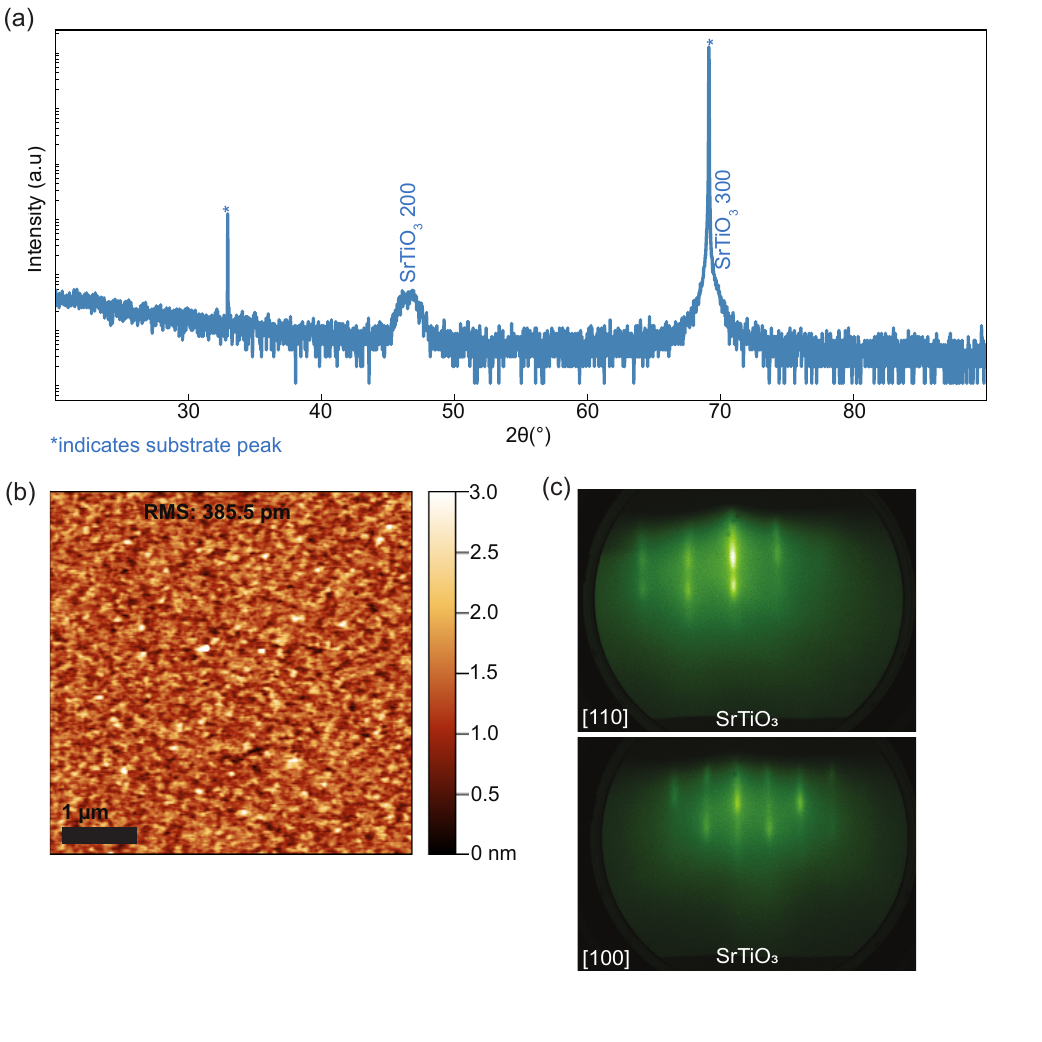}
    \caption{SrTiO$_3$/SiO$_2$/Si substrate characterization.
    (a) The XRD pattern of the as received La Luce Cristillina substrates shows single crystalline SrTiO$_3$.
    (b) The AFM shows an RMS roughness of 385.5 picometers. (c) The RHEED of the SrTiO$_3$ surface at our synthesis temperature of \ensuremath{800\,{}^{\circ}\mathrm{C}}. The film has modulated streaks indicative of a multilevel stepped surface \protect\citeSI{hasegawa2012reflection}.
    }
    \label{fig:LLC}
\end{figure}

\begin{figure}[h!]
    \centering
    \includegraphics[
        width=\textwidth,
        height=0.58\textheight,
        keepaspectratio
    ]{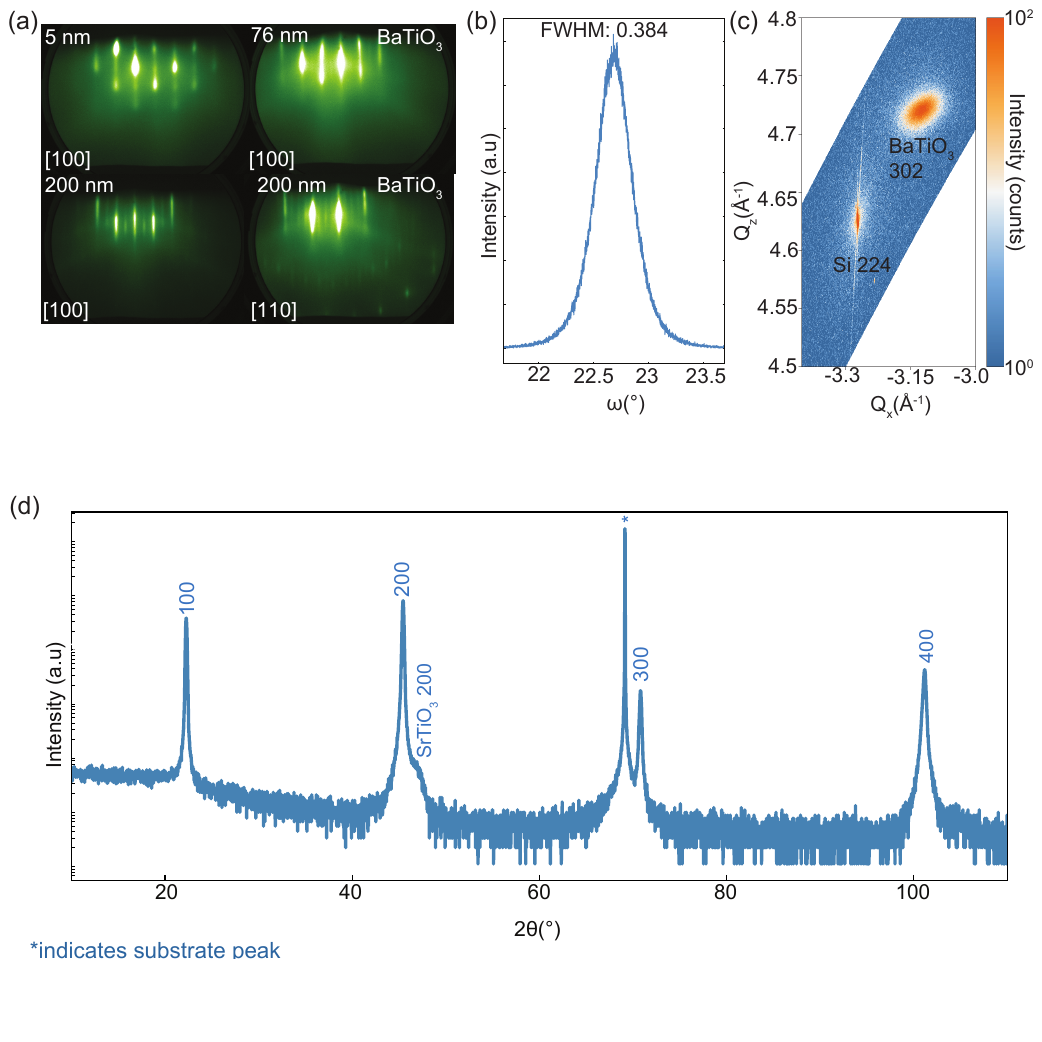}
    \caption{\BTO on SrTiO$_3$/SiO$_2$/Si characterization.
    (a) The \textit{in situ} RHEED of \BTO synthesis on SrTiO$_3$/SiO$_2$/Si shows that in the first 5 nm of growth, the film is spotty, which is a result of some roughness on the film. This could be due to the starting template substrate which was not fully smooth by RHEED. At 76 nm, the film starts to become smooth again. At 200 nm both the [100] and [110] azimuths of the \BTO thin-film show a flat surface with small domains. There is an appearance of 1st and 2nd order Laue zones indicating a relatively high quality thin-film structure. We also observe 3rd order streaks on the [110] azimuth which could be due to TiO$_2$ surface termination. (b) The rocking curve measurement from XRD shows a full-width-half-maximum of 0.384, without taking into account the substrate rocking curve.  (c) The reciprocal space map (RSM) of \BTO reveals a largely relaxed thin-film structure in relation to the silicon substrate. (d) The Bragg reflections on XRD of \BTO on SrTiO$_3$/SiO$_2$/Si shows $a$-axis out-of-plane films. }
    \label{fig:synthesis characterization}
\end{figure}

\begin{figure}[h!]
    \centering
    \includegraphics[
        width=\textwidth,
        height=0.58\textheight,
        keepaspectratio
    ]{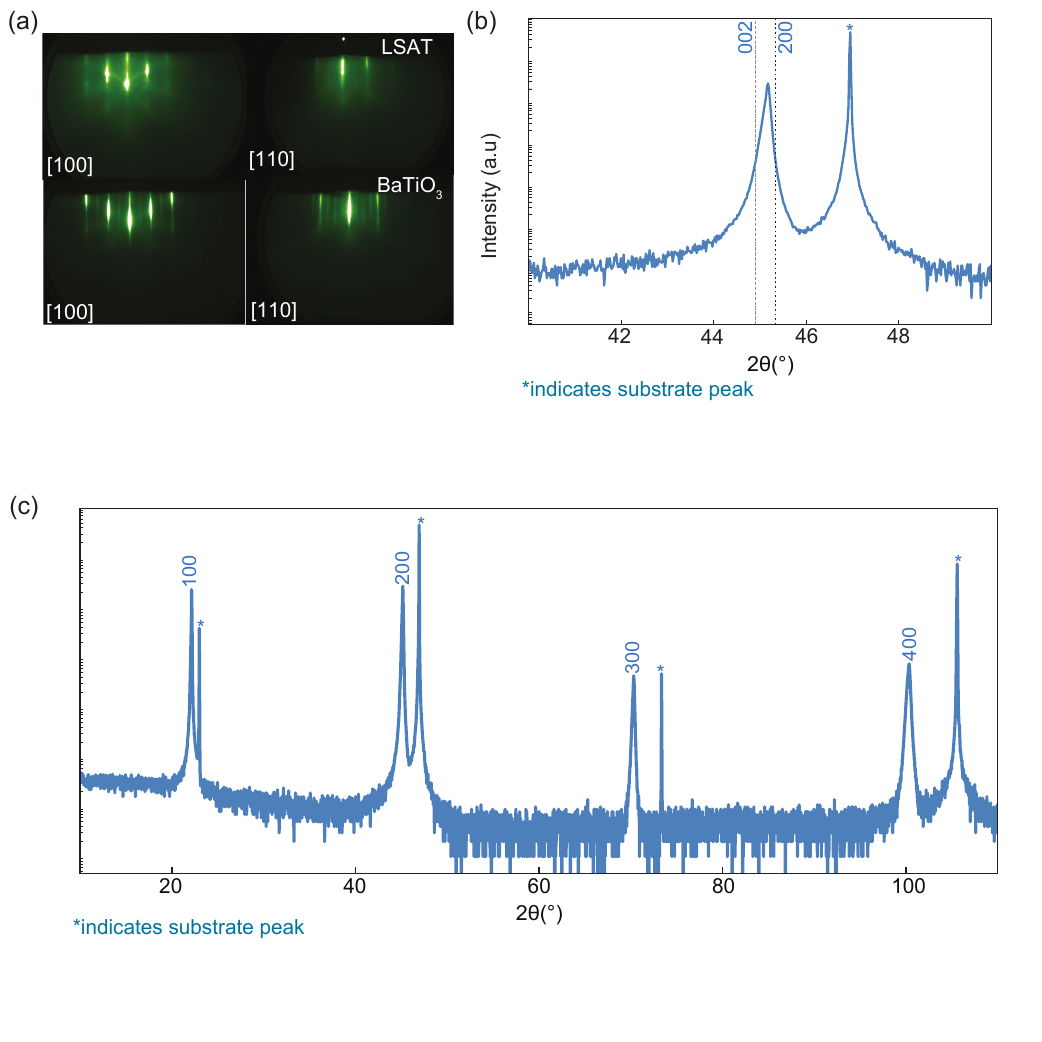}
    \caption{Characterization of \BTO on LSAT. (a) RHEED images show a smooth LSAT surface at \ensuremath{900\,{}^{\circ}\mathrm{C}\ } which is the growth temperature. Post synthesis we observe half-order streaks in the [100] azimuth, indicative of stoichiometric \BTO. (b) The XRD zoom in around the 002/200 \BTO shows a mixed $a/c$-axis out-of-plane. Using Nelson Riley fitting we extract a lattice parameter of \ensuremath{4.0123\,\text{\AA}}   (c) The full XRD of \BTO on LSAT shows single crystalline Bragg reflections.
    }
    \label{fig:LSAT growth}
\end{figure}

\begin{figure}[h!]
    \centering
    \includegraphics[
        width=\textwidth,
        height=0.58\textheight,
        keepaspectratio
    ]{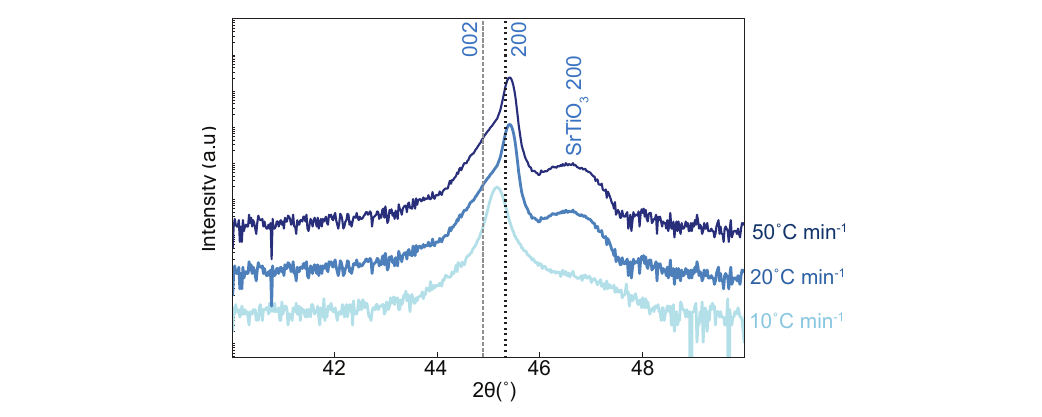}
    \caption{Films cooled down post synthesis at different cooling rates tend to result in different orientations of \BTO and this is largely due to that there is a large thermal expansion mismatch between \BTO and the silicon substrate, so \BTO contracts faster than the rest of the stack. In dark blue, the film was cooled at \ensuremath{50\,{}^{\circ}\mathrm{C}\,\mathrm{min}^{-1}} which resulted in a lattice parameter of \ensuremath{3.994\,\text{\AA}} which is close to the expected $a$-axis \BTO (\ensuremath{3.997\,\text{\AA}}) . In steel blue, the film was cooled at \ensuremath{20\,{}^{\circ}\mathrm{C}\,\mathrm{min}^{-1}} giving a lattice parameter of \ensuremath{3.989\,\text{\AA}} which indicates a largely $a$-axis \BTO out-of-plane and in light blue, the film was cooled at \ensuremath{10\,{}^{\circ}\mathrm{C}\,\mathrm{min}^{-1}} with a lattice parameter of \ensuremath{4.009\,\text{\AA}} which is closer to mixed axis \BTO. $c$-axis out-of-plane \BTO has a lattice parameter of \ensuremath{4.034\,\text{\AA}}. These results indicate that we can tune the orientation of \BTO on silicon substrates by taking advantage of the large thermal expansion mismatch using cooling rates.
    }
    \label{fig:cooling rates}
\end{figure}

\begin{figure}[h!]
    \centering
    \includegraphics[
        width=\textwidth,
        height=0.58\textheight,
        keepaspectratio
    ]{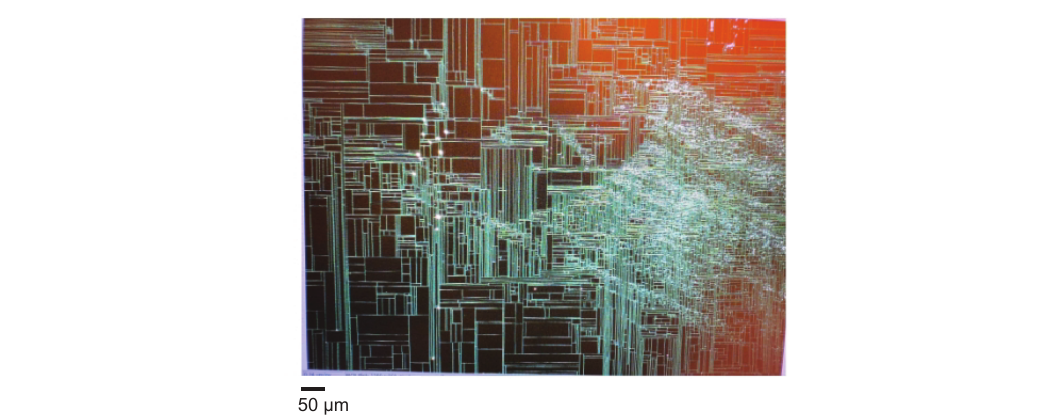}
    \caption{Cracking
    in films thicker than 230 nm, we observe crystallographic cracking on the SrTiO$_3$/SiO$_2$/Si substrate stack with slow cooling.
    }
    \label{fig:cracking}
\end{figure}

\begin{figure}[h!]
    \centering
    \includegraphics[
        width=\textwidth,
        height=0.58\textheight,
        keepaspectratio
    ]{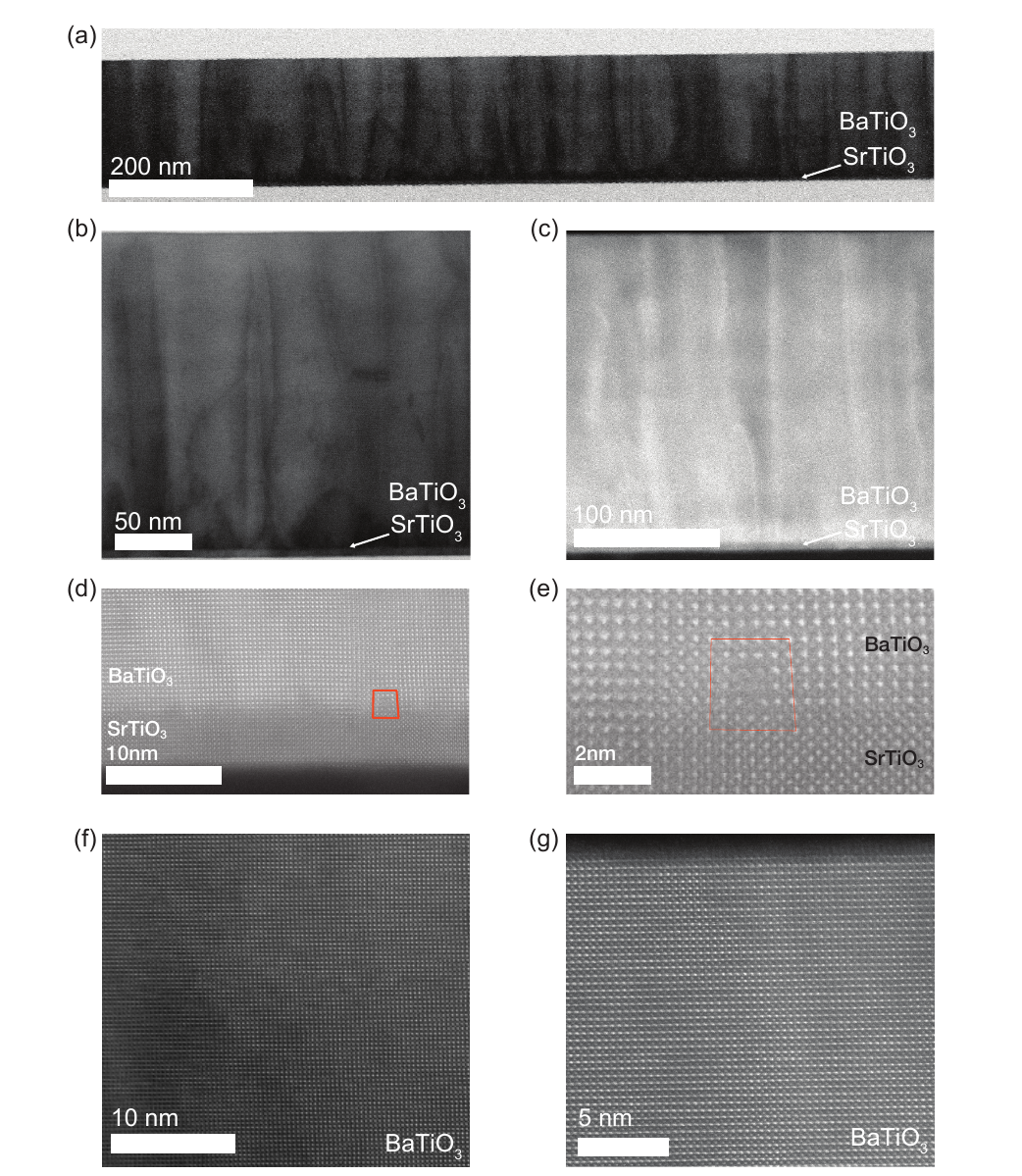}
    \caption{STEM of \BTO on SrTiO$_3$/SiO$_2$/Si. (a) STEM bright field image of \BTO on SrTiO$_3$/SiO$_2$/Si shows dislocations throughout the film. (b) A close up image reveals the dislocations propagating from the SrTiO$_3$/SiO$_2$/Si substrate. This is due to the film trying to release strain as it becomes thicker. (c) A dark field view of the dislocations. (d,e) Atomic resolution image of a dislocation at the BaTiO$_3$/SrTiO$_3$ interface. (f) The \BTO thin-film shows a largely crystalline thin-film. (g) The upper surface of the \BTO thin-film is more crystalline and ordered when compared to the bottom of the film. At the top layers of the film, the film is fully relaxed, which corresponds to the high quality top surface observed by RHEED.
    }
    \label{fig:cracking STEM}
\end{figure}

\begin{figure}[h!]
    \centering
    \includegraphics[
        width=\textwidth,
        height=0.58\textheight,
        keepaspectratio
    ]{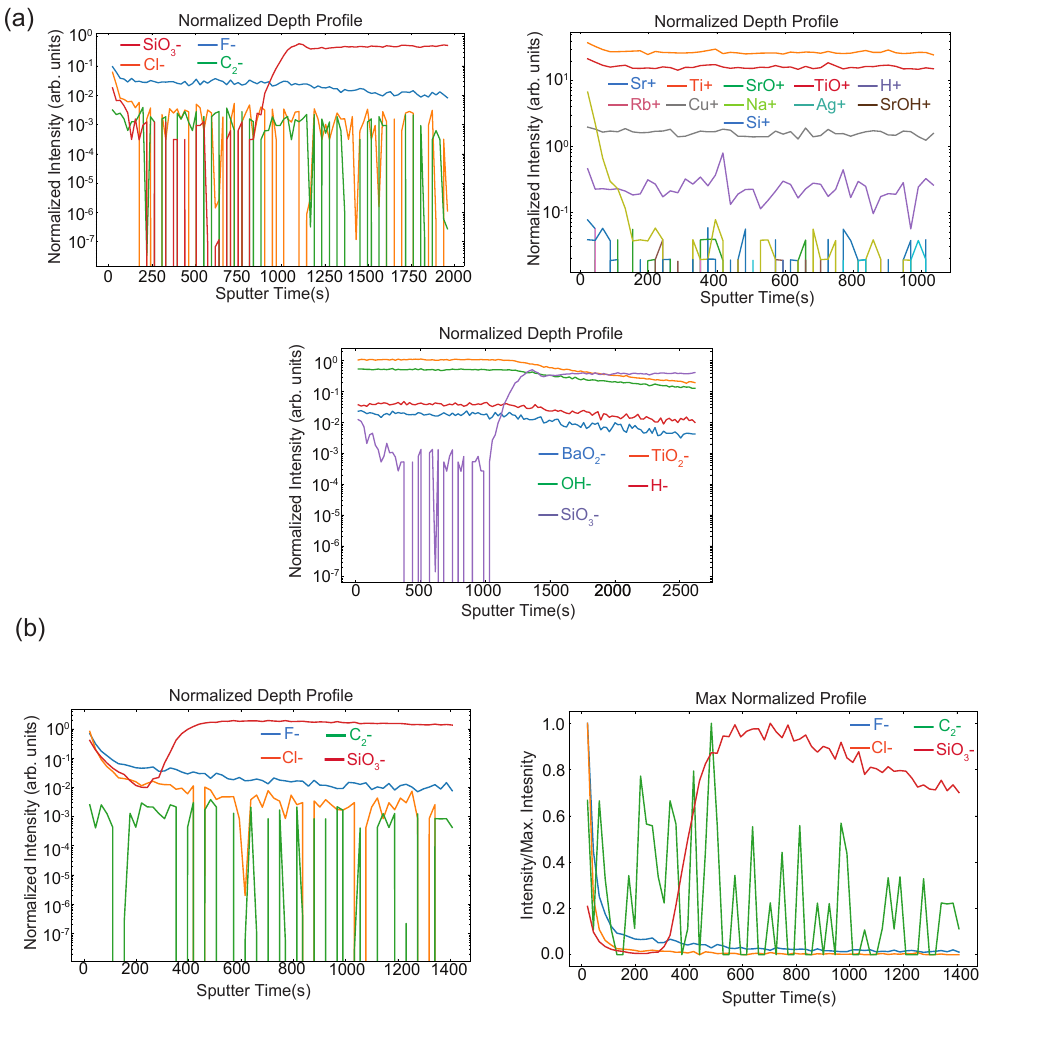}
    \caption{Time-of-Flight Secondary Ion Mass Spectrometry (ToF-SIMS) (a) The SIMS measurements of \BTO thin films post synthesis show that there is no evidence of carbon incorporation above the noise floor of the instrument. (b) SIMS measurements post device fabrication show no evidence of significant hydrogen incorporation \protect\citeSI{gonzalez2024absence}. We intentionally looked for hydrogen since it has been reported that some fabrication processes can lead to hydrogen absorption and lead to losses in \BTO devices if not annealed out post fabrication \protect\citeSI{eltes2016low}. 
    }
    \label{fig:sims}
\end{figure}

\begin{figure}[h!]
    \centering
    \includegraphics[
        width=\textwidth,
        height=0.58\textheight,
        keepaspectratio
    ]{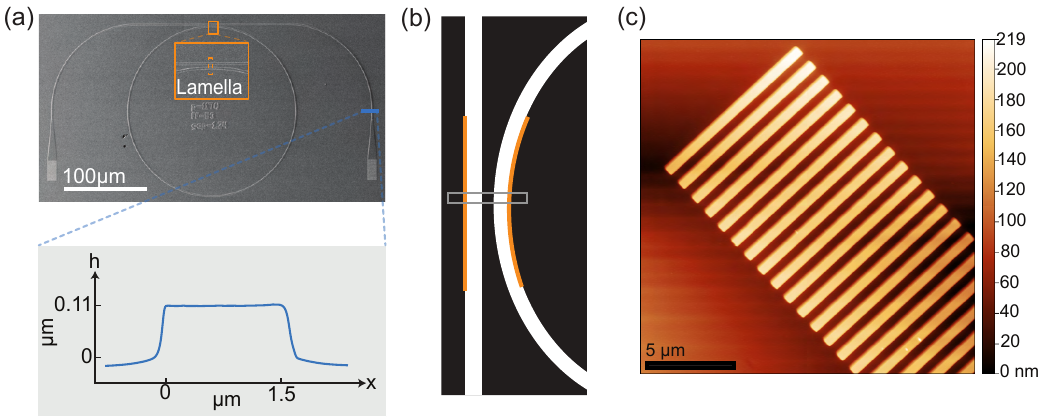}
    \caption{Device characterization.
    (a) The SEM image of a ring resonator and its bus waveguide. The orange inset shows the region where the lamella for STEM images was extracted from. The inset in blue shows the AFM height profile of waveguide with an angle of \ensuremath{72^{\circ}}. (b) The outer edges of the waveguides are labeled in orange. This is where the defective regions under STEM are more pronounced. (c) AFM image of the grating couplers. 
    }
    \label{fig:AFM}
\end{figure}

\begin{figure}[h!]
    \centering
    \includegraphics[
        width=\textwidth,
        height=0.58\textheight,
        keepaspectratio
    ]{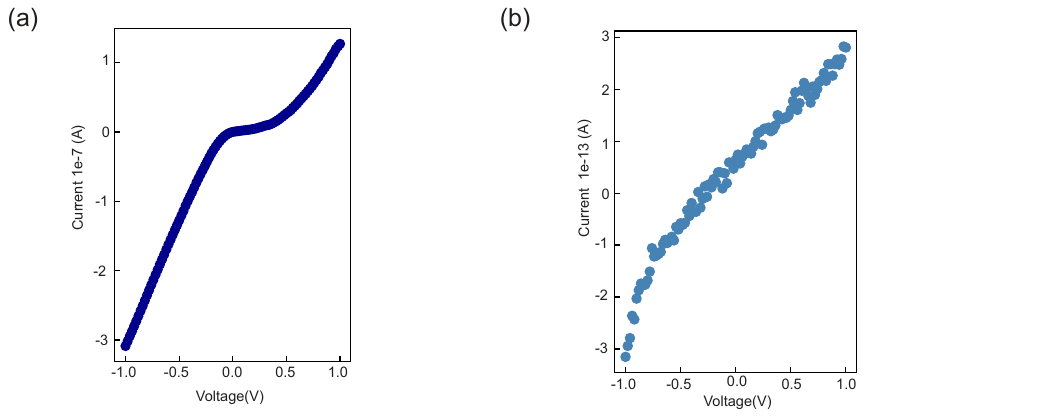}
    \caption{ Two probe measurements of \BTO on SrTiO$_3$/SiO$_2$/Si. (a) As synthesized \BTO thin films are conductive by two probe measurements due to oxygen vacancies. Since we are doing synthesis on a silicon substrate, films are harder to fully oxidize despite supplying TiO$_2$ from TTIP and additional molecular oxygen. (b) Post synthesis oxygen annealing makes films fully insulating on this stack. We also note that device fabrication also does lead to some oxygen losses, so it is key to anneal films post device fabrication in order to enable light transmission through the films. 
    }
    \label{fig:electrical transport}
\end{figure}

\begin{figure}[h!]
    \centering
    \includegraphics[
        width=\textwidth,
        height=0.58\textheight,
        keepaspectratio
    ]{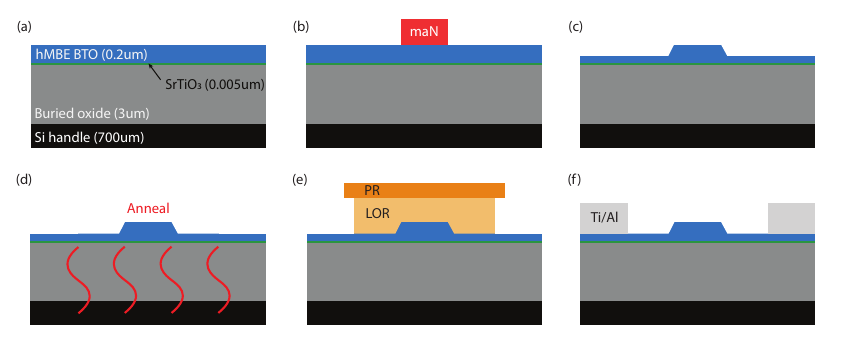}
    \caption{Device fabrication flow.
    (a)-(d) Waveguide fabrication process. (e)-(f) Liftoff process.
    }
    \label{fig:device fabrication}
\end{figure}

\begin{figure}[h!]
    \centering
    \includegraphics[
        width=\textwidth,
        height=0.58\textheight,
        keepaspectratio
    ]{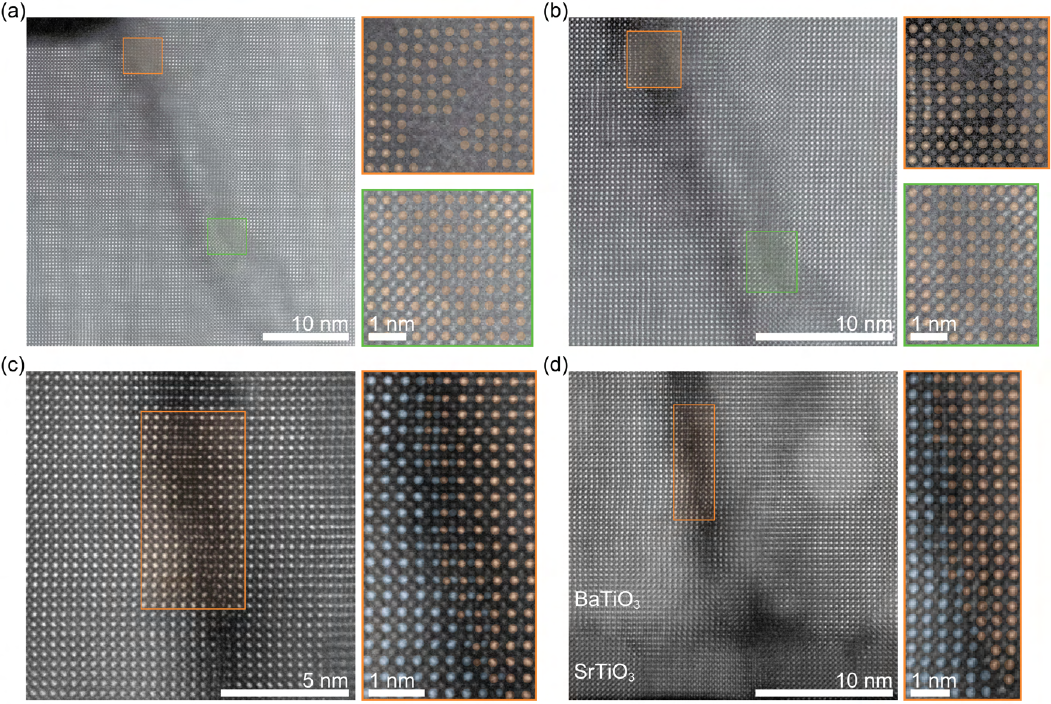}
    \caption{ STEM of \BTO on SrTiO$_3$/SiO$_2$/Si around barium depleted region. (a,b) Near the etched surface, the defective region is marked by a decrease in intensity in the HAADF image. Some crystalline order is visible in projection. (c,d) Near the substrate interface, the defective region propagates through antiphase boundaries. Local crystalline order is preserved. Atomic columns in are highlighted as a guide to the eye.}
    \label{fig:defect STEM}
\end{figure}

\begin{figure}[h!]
    \centering
    \includegraphics[
        width=\textwidth,
        height=0.58\textheight,
        keepaspectratio
    ]{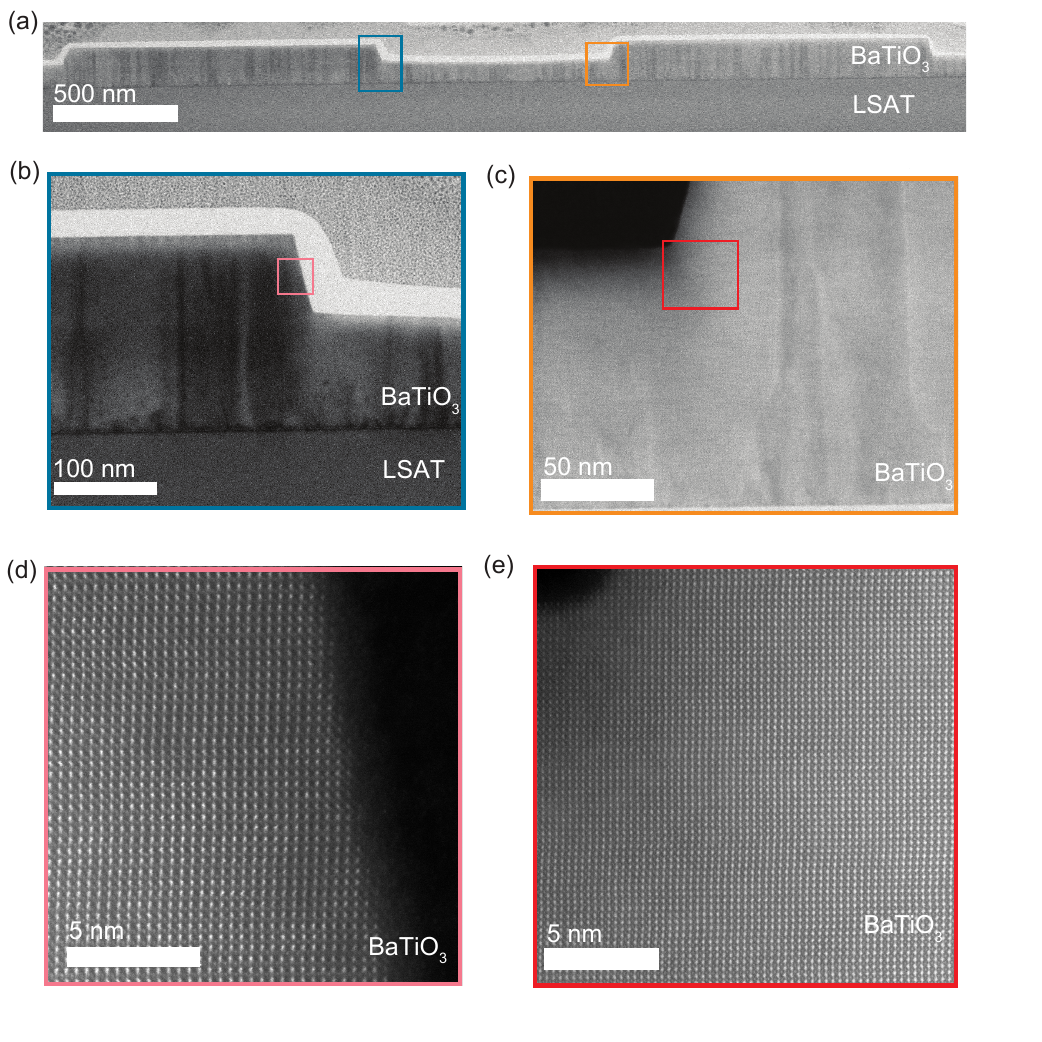}
     \caption{STEM of \BTO on LSAT.(a) STEM bright field image of \BTO on LSAT (100) shows some dislocations throughout the film. (b) A close up image of one waveguide edge. (c) A dark field view of the dislocations. (d) The \BTO thin-film shows a largely crystalline thin-film all the way to the first few atomic panes of the waveguide. (e) The vertex of the sidewall is shown, and there are no defective regions as seen on the \BTO on SrTiO$_3$/SiO$_2$/Si.
    }
    \label{fig:LSAT STEM}
\end{figure}

\begin{figure}[h!]
    \centering
    \includegraphics[
        width=\textwidth,
        height=0.58\textheight,
        keepaspectratio
    ]{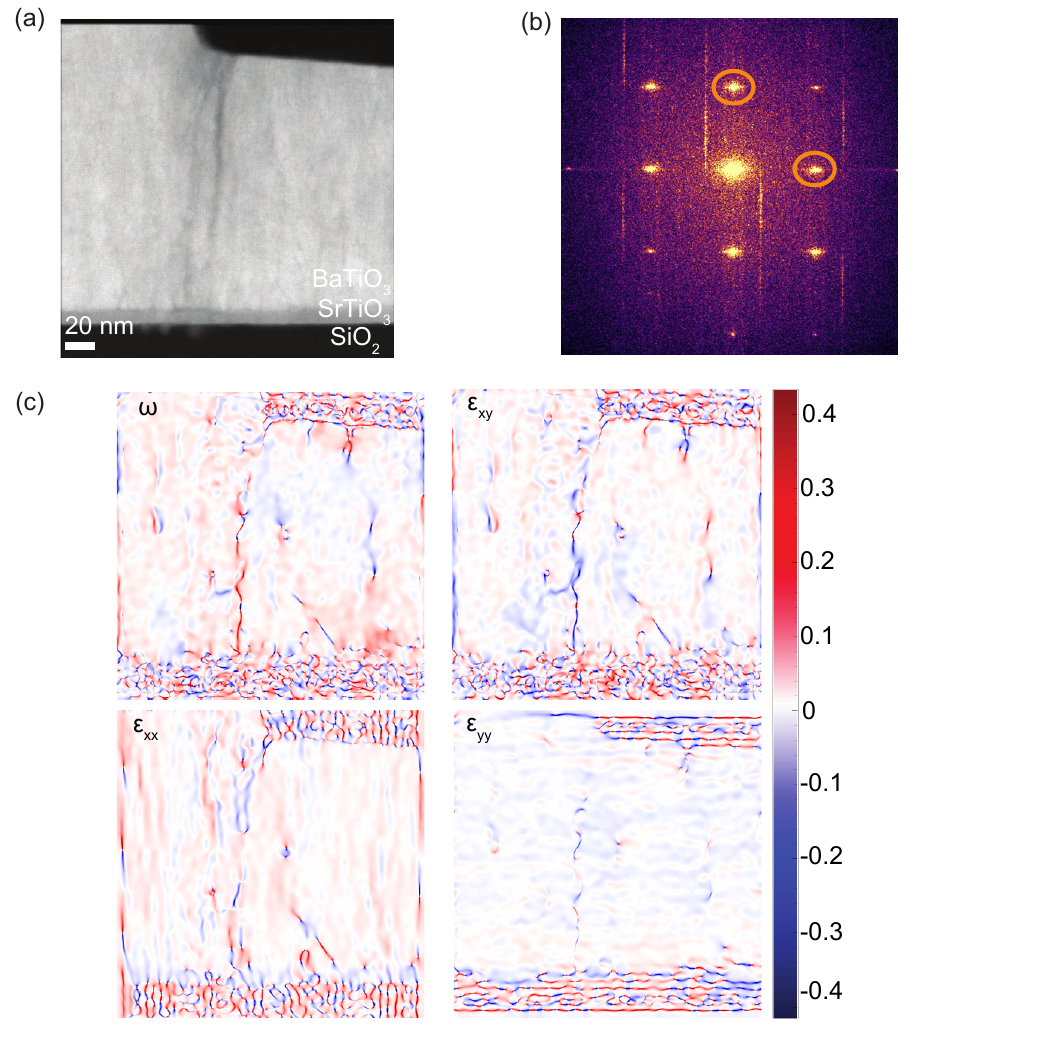}
    \caption{Strain mapping of one of the etched corners of the waveguide structures using Geometric Phase Analysis (GPA) \protect\citeSI{ma2025temcompanion}. Strain is mapped across four components: phase, shear, x, and y. We can observe distinct regions of strain along the Ba-deficient region.
    }
    \label{fig:strain analysis}
\end{figure}

\clearpage
\bibliographystyleSI{achemso}
\makeatletter
\begingroup
  \let\bibliography\acs@bibliography
  \bibliographySI{references}
\endgroup
\makeatother
\end{document}